\documentclass[aps,pra,reprint,superscriptaddress,amsmath,amssymb,nofootinbib,floatfix]{revtex4-2}
\usepackage[T1]{fontenc}
\usepackage{lmodern,graphicx,booktabs}
\begin{document}
\lefthyphenmin=3\relax\righthyphenmin=3\relax
\title{Effect of a tunneling conductivity on absorption and the gap field in a nanoparticle-on-graphene-on-mirror cavity}
\author{Elif Ozturk}
\email{elifozturk24@hacettepe.edu.tr}
\affiliation{Institute of Nuclear Sciences, Hacettepe University, 06800 Ankara, Türkiye}
\affiliation{Department of Nanotechnology and Nanomedicine, Graduate School of Science and Engineering, Hacettepe University, 06800 Ankara, Türkiye}
\author{Mehmet Emre Tasgin}
\affiliation{Institute of Nuclear Sciences, Hacettepe University, 06800 Ankara, Türkiye}
\author{Ramazan Sahin}
\affiliation{Department of Astronomy and Space Sciences, Atatürk University, Faculty of Science, Erzurum 25050, Türkiye}
\affiliation{Türkiye National Observatories, DAG, Erzurum 25025, Türkiye}
\begin{abstract}
We study the absorption of a gold sphere and a gold mirror separated by a single layer of graphene. In our three-dimensional calculations for a 60~nm sphere, raising the chemical potential of graphene from 0.10 to 1.00~eV reduces the absorption at 640~nm by 4.05\% if the current in graphene is confined to the plane of the layer. On including an effective tunneling conductivity normal to graphene, we obtain a 24.04\% increase for the same change in chemical potential. At 688~nm the corresponding changes are $+3.84\%$ and $-27.63\%$. At 640~nm and 1.00~eV, including tunneling reduces the maximum field in the graphene midplane from 183 to 100 times the incident field, yet nearly doubles the field 4~nm from the axis. We find that the intensity shifts outwards even while the normal displacement current exceeds the conduction current in the spacer.
\end{abstract}
\maketitle

\section{Introduction}

In a nanoparticle-on-mirror cavity the field under the particle depends strongly on its distance from the metal film~\cite{ref2,ref3,ref6}. One can vary this distance in steps of a single atomic layer by placing graphene on the film~\cite{ref4}. With graphene there is a second possibility. One can change the optical response by doping the layer~\cite{ref5}. Here we keep the number of layers and the particle position fixed.

As two metal particles approach one another their plasmons couple more strongly~\cite{ref10,ref7}. At subnanometer separations the spatial extent of the induced charge in the metal becomes important~\cite{ref2,ref8,ref14}. Electrons can also tunnel across the gap~\cite{ref1,ref15}. Savage \textit{et al.}~\cite{ref1} followed the optical response of a gold junction as the two surfaces were brought into contact. In a nanoparticle-on-mirror cavity Chen \textit{et al.}~\cite{ref21} studied tunneling by measuring the scattering and Raman spectra for different numbers of graphene layers.

A tunnel current can itself excite an optical antenna~\cite{ref17}. One can also vary the field of an optically driven antenna by electrical means. For instance, Ovali and Tasgin~\cite{ovali} proposed to tune the field in a plasmonic gap by shifting a Fano resonance. In the present case a plane wave illuminates the particle and we vary the chemical potential $E_F$ of the graphene monolayer underneath it.

Even in the absence of tunneling, doping changes the optical absorption of graphene~\cite{ref16,ref18}. For instance, at $E_F=1$~eV the interband edge $2E_F$ lies just above the energy of a 640~nm photon. Pauli blocking then reduces the in-plane loss. What happens to the absorption of the whole cavity if the same change in $E_F$ also increases the current normal to the graphene layer?

\begin{figure}[t]
\centering
\includegraphics[width=.92\linewidth]{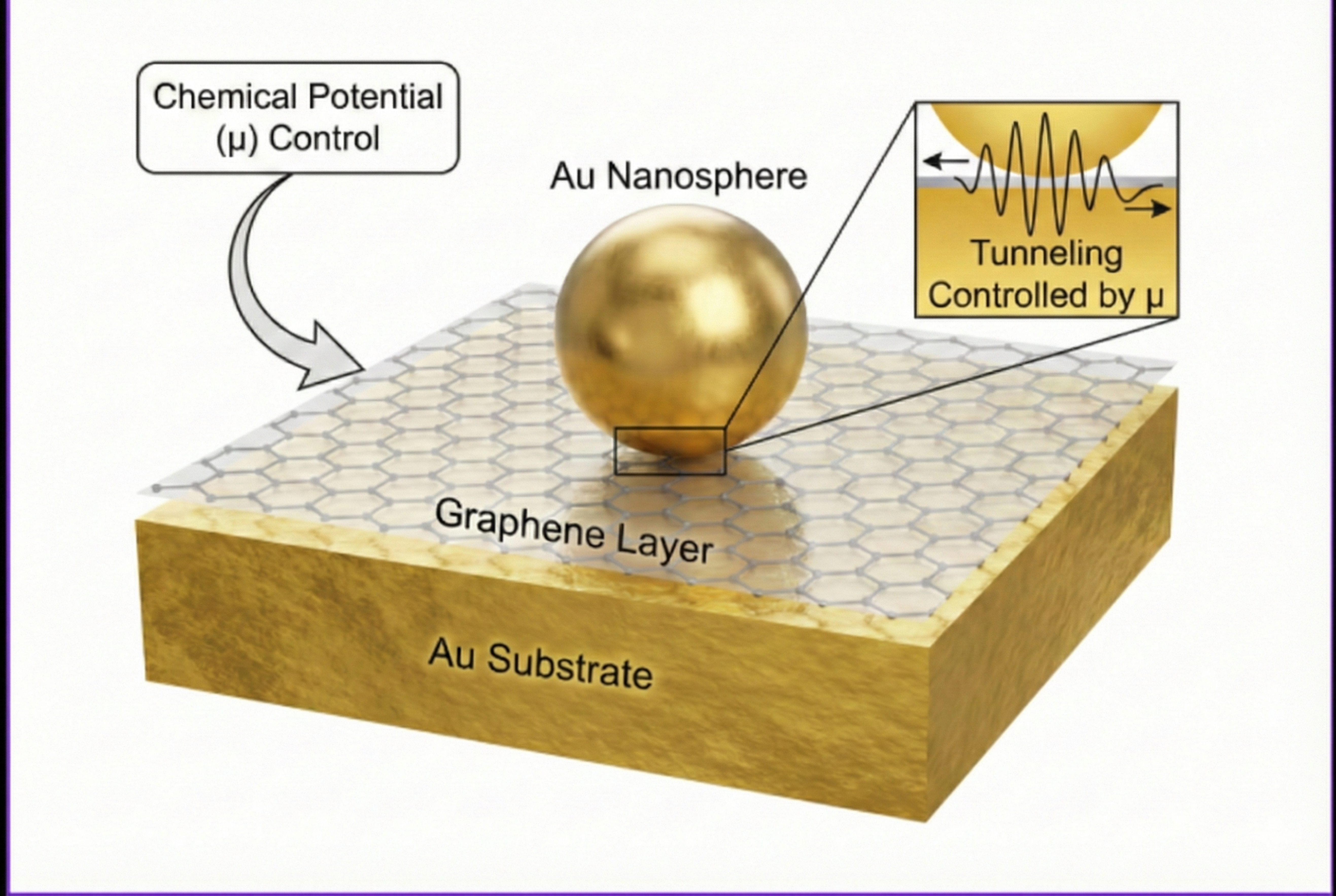}
\caption{A gold sphere of radius $R=30$~nm rests on a graphene monolayer of thickness $d=0.34$~nm on gold. The inset illustrates the dependence of the tunneling conductivity on the chemical potential $\mu=E_F$.}
\label{fig:cavity}
\end{figure}

We solve Maxwell's equations for the cavity in Fig.~\ref{fig:cavity}. Following Esteban \textit{et al.}~\cite{ref11,ref12}, we account for tunneling by introducing an effective conductivity in the gap. For comparison we set this conductivity to zero and retain the in-plane response of graphene at each $E_F$. We find that, with tunneling included, the increase in the power absorbed by gold at 640~nm alone exceeds the decrease in the power dissipated by in-plane currents in graphene.

\section{The nanoparticle on a graphene-covered mirror}

We take the surface of the gold mirror to be at $z=0$. Graphene occupies $0<z<d$, with $d=0.34$~nm. The center of the gold sphere of radius $R=30$~nm is at $z=R+d$. We illuminate the particle from above at normal incidence, with the electric field along $x$. In this geometry $E_z$ changes sign on crossing the $x=0$ plane. Hence the normal field vanishes just where the two metal surfaces come closest. We follow the two maxima on either side of the sphere axis. For oblique incidence, a $p$-polarized wave would also drive a dipole along $z$. We restrict the following discussion to normal incidence.

We use the optical constants of Johnson and Christy~\cite{ref19} for both the particle and the mirror. We keep the dielectric function of gold local. We thus neglect finite-size corrections to the metal response~\cite{ref9} and the nonlocal screening which can reduce the field in a narrow gap~\cite{ref2,ref8,ref14}.

\subsection{Current in the plane of graphene}

The wavelengths in our calculation range from 400 to 850~nm. For $E_F=1$~eV the interband edge, $\hbar\omega=2E_F$, lies near 620~nm, well within this interval. We therefore retain both terms in the sheet conductivity $\sigma_{\rm 2D}=\sigma_{\rm intra}+\sigma_{\rm inter}$. At temperature $T$ these are~\cite{ref18}
\begin{equation}
\begin{aligned}
\sigma_{\rm intra}(\omega)&=\frac{ie^2k_BT}{\pi\hbar^2(\omega+i\Gamma)}\\
&\quad\times\left[\frac{E_F}{k_BT}+2\ln(1+e^{-E_F/(k_BT)})\right],\\
\Gamma&=\frac{ev_F^2}{\mu_{\rm mob}E_F},
\end{aligned}
\end{equation}
\begin{equation}
\begin{aligned}
\sigma_{\rm inter}(\omega)&=\frac{e^2}{4\hbar}\left[\frac12+\frac1\pi\arctan\left(\frac{\hbar\omega-2E_F}{2k_BT}\right)\right.\\
&\left.-\frac{i}{2\pi}\ln\frac{(\hbar\omega+2E_F)^2}
{(\hbar\omega-2E_F)^2+(2k_BT)^2}\right],
\end{aligned}
\end{equation}
We use $T=300$~K, $v_F=10^6$~m/s and a mobility $\mu_{\rm mob}=1.0~\mathrm{m^2/(V\,s)}$~\cite{tran}. In evaluating the conductivities we express $E_F$ in joules. With the time dependence $e^{-i\omega t}$, the in-plane relative permittivity of a layer of thickness $d$ is
\begin{equation}\label{eq:parallel}
\varepsilon_\parallel(\omega,E_F)=\varepsilon_b+\frac{i[\sigma_{\rm intra}(\omega,E_F)+\sigma_{\rm inter}(\omega,E_F)]}{\varepsilon_0\omega d},
\end{equation}
where $\varepsilon_b=2.5$. At 640~nm the imaginary part of $\varepsilon_\parallel$ drops from 6.80 to 1.51 as we increase $E_F$ from 0.10 to 1.00~eV. We will compare this decrease with the change in the power dissipated in the layer.

\subsection{Current normal to graphene}

At a distance $r$ from the sphere axis there is an additional spacing $\Delta z_{\rm air}(r)=R-\sqrt{R^2-r^2}$ between graphene and the sphere. We include this distance in the Wentzel--Kramers--Brillouin (WKB) factor for tunneling. We take
\begin{equation}\label{eq:vertical}
\begin{aligned}
\varepsilon_\perp(r,\omega,E_F)&=\varepsilon_b+i\frac{\sigma_{\rm tun}(r,E_F)}{\varepsilon_0\omega},\\
\sigma_{\rm tun}(r,E_F)&=\sigma_{0,\rm ref}\left(\frac{E_F}{1\ \mathrm{eV}}\right)\\
&\quad\times e^{-\beta(E_F)d-\beta_{\rm vac}\Delta z_{\rm air}(r)},
\end{aligned}
\end{equation}
where $\beta(E_F)=2\sqrt{2m_e(\Phi_0-E_F)}/\hbar$ and $\beta_{\rm vac}=2\sqrt{2m_e\Phi_{\rm Au}}/\hbar$. Here $\Phi_0=1.50$~eV, $\Phi_{\rm Au}=5.1$~eV and $\sigma_{0,\rm ref}=2.5\times10^6$~S/m. We assign the additional conductivity to the graphene layer. The air above graphene enters the exponent in Eq.~(\ref{eq:vertical}) and retains its dielectric constant in the Maxwell calculation. The model specifies the optical response of the spacer. It does not give the microscopic current across the air gap.

Two assumptions in Eq.~(\ref{eq:vertical}) determine how rapidly the conductivity increases with doping. We take the prefactor proportional to $E_F$ and lower the barrier from $\Phi_0$ to $\Phi_0-E_F$. On going from 0.10 to 1.00~eV we gain a factor of 10 from the prefactor and a further factor of 5.25 from the change in barrier height. For these two chemical potentials $\beta(E_F)$ is 12.124 and 7.245~$\mathrm{nm}^{-1}$, respectively. The conductivity at $r=0$ increases from $4.05\times10^3$ to $2.13\times10^5$~S/m. At any one $E_F$ a change in the prefactor can compensate a change in the barrier height at all $r$. One would therefore need more than one value of $E_F$ to determine these parameters independently. We neglect the dispersion of $\sigma_{\rm tun}$ over the band of interest. A microscopic calculation of the tunnel current can give a frequency-dependent conductivity~\cite{draxl}.

The lateral extent of the conducting region follows from the curvature of the sphere. For $r\ll R$, $\Delta z_{\rm air}\simeq r^2/(2R)$, so that
\begin{equation}\label{eq:radius}
\frac{\sigma_{\rm tun}(r,E_F)}{\sigma_{\rm tun}(0,E_F)}
\simeq \exp[-(r/r_t)^2],\quad r_t=\sqrt{\frac{2R}{\beta_{\rm vac}}}.
\end{equation}
Here $\beta_{\rm vac}=23.14~\mathrm{nm}^{-1}$. Since the factor containing $E_F$ cancels in Eq.~(\ref{eq:radius}), doping changes the magnitude of the conductivity without changing its $1/e$ radius $r_t$.

We divide the region $r<5$~nm into five concentric zones, each 1~nm wide, and use the conductivity at the midpoint of each zone. At $E_F=1.00$~eV the first and last zones have conductivities $1.93\times10^5$ and 82.6~S/m, respectively. Outside the last zone we put $\sigma_{\rm tun}=0$.

For a given field $E_z$, the conduction and background displacement currents in the spacer are $\sigma_{\rm tun}E_z$ and $-i\omega\varepsilon_0\varepsilon_b E_z$, respectively. We compare their magnitudes by means of
\begin{equation}\label{eq:eta}
\eta(r,E_F,\omega)=\frac{\sigma_{\rm tun}(r,E_F)}{\omega\varepsilon_0\varepsilon_b}.
\end{equation}
At $x=0$ both currents vanish. There $\eta$ compares the material coefficients only.

\begin{figure*}[t]
\centering
\includegraphics[width=.96\linewidth]{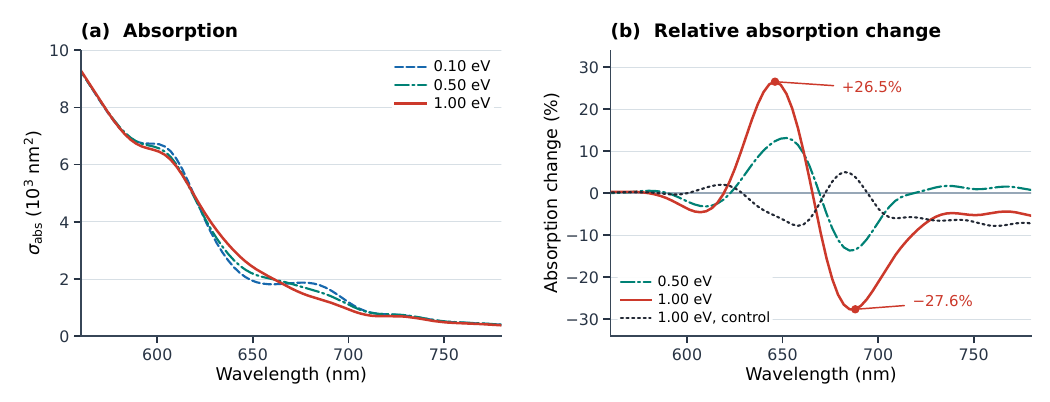}
\caption{(a) Absorption of the cavity in Fig.~\ref{fig:cavity} for three chemical potentials of graphene. (b) Percentage change in absorption upon raising $E_F$ from 0.10~eV to the value indicated. For the dotted curve we set $\sigma_{\rm tun}=0$ at both chemical potentials. The two points mark the extrema of the solid curve on the 3~nm wavelength grid.}
\label{fig:spectra}
\end{figure*}

\subsection{Calculation of the cross sections}

We solve Maxwell's equations in three dimensions using the finite-difference time-domain (FDTD) method (Ansys Lumerical 2020 R2.3). We calculate the spectra on grid A at $E_F=0.10$, 0.50 and 1.00~eV. For the two end values we repeat the calculation with $\sigma_{\rm tun}=0$ in all five zones. We refer to these two calculations as the controls. Graphene is present in both controls, with $\varepsilon_\parallel$ given by Eq.~(\ref{eq:parallel}) and $\varepsilon_\perp=2.5$.

We obtain the power absorbed in the cavity from the net inward flux through a closed surface $T_{\rm total}$ inside the total-field region. An outer surface $T_{\rm scat}$ encloses the source and gives the power scattered outwards. For an incident intensity $I_0$ in air, the cross sections are
\[
\begin{aligned}
\sigma_{\rm abs}&=-\frac{1}{I_0}\oint_{T_{\rm total}}\langle\mathbf S_{\rm tot}\rangle\cdot d\mathbf A,\\
\sigma_{\rm scat}&=\frac{1}{I_0}\oint_{T_{\rm scat}}\langle\mathbf S_{\rm scat}\rangle\cdot d\mathbf A .
\end{aligned}
\]
The brackets denote a time average and $d\mathbf A$ points outwards. The inner surface encloses the sphere and a portion of the graphene and gold film. We include the absorption in all three in $\sigma_{\rm abs}$. We give the dimensions of the two boxes and the grid spacings in the Appendix.

\section{Results and discussion}

\subsection{Absorption upon doping graphene}

Figure~\ref{fig:spectra}(a) shows the absorption spectra for three values of $E_F$ with tunneling included. The extinction $\sigma_{\rm abs}+\sigma_{\rm scat}$ peaks at 532~nm, where gold absorbs strongly. Its peak value of about $12.4\times10^3~\mathrm{nm}^2$ changes by less than 0.1\% upon doping. The scattering maximum occurs at 529~nm.

Wang~\cite{wang} measured a scattering peak at 640~nm for a 60~nm gold particle separated from a gold film by a single graphene layer. We examine the fields at this wavelength. For the normally incident plane wave used here we do not resolve a separate scattering peak at 640~nm. The change in absorption at this wavelength alone cannot identify the mode observed in Ref.~\cite{wang}.

At 640~nm we obtain absorption cross sections of 2414.9, 2659.7 and 2995.4~$\mathrm{nm}^2$ for $E_F=0.10$, 0.50 and 1.00~eV, respectively. These values give increases of 10.1\% and 24.04\% relative to 0.10~eV. For the same change from 0.10 to 1.00~eV in the absence of tunneling, the absorption drops from 2373.7 to 2277.6~$\mathrm{nm}^2$, i.e., by 4.05\%.

In Fig.~\ref{fig:spectra}(b) we normalize each change to the absorption at 0.10~eV for the same model. For $E_F=1.00$~eV the solid curve reaches its maximum of $+26.52\%$ at 646~nm and its minimum of $-27.63\%$ at 688~nm. At the same wavelengths the control gives $-5.34\%$ and $+3.84\%$. A shift of a resonance can increase absorption on one side and reduce it on the other. We therefore cannot infer a linewidth change or the appearance of a charge transfer plasmon from the change of sign with wavelength~\cite{ref1,ref12,ref15}.

To find the effect of the vertical conductivity at a given doping, we compare the two calculations at the same $E_F$. At 1.00~eV and 640~nm, for instance, we now compare 2995.4 with 2277.6~$\mathrm{nm}^2$. The increase is 31.5\%. The corresponding changes at 646 and 688~nm are $+35.4\%$ and $-30.6\%$.

\begin{figure*}[t]
\centering
\includegraphics[width=.92\linewidth]{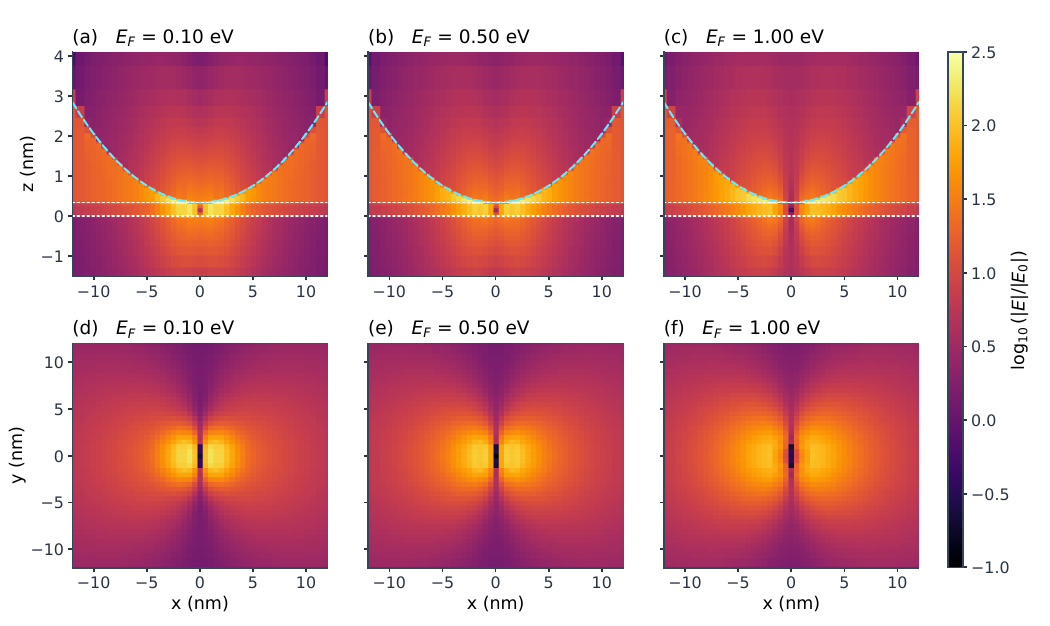}
\caption{Field enhancement at 640~nm with the tunneling conductivity included. (a)--(c) Sections through the center of the sphere at $y=0$. The dashed curve follows the sphere surface. The two dotted lines enclose the graphene layer. (d)--(f) Sections halfway through graphene, at $z=0.17$~nm. The same logarithmic scale applies to all six panels.}
\label{fig:fields}
\end{figure*}

\subsection{Field in the gap}

Consider two points on the line $y=0$ in the graphene midplane [Fig.~\ref{fig:fields}(d)]. At $x=1$~nm, where the field is largest at 0.10~eV, the amplitude $F=|\mathbf E|/|E_0|$ falls from 173.0 to 38.3 when we increase $E_F$ to 1.00~eV. At $x=4$~nm it rises from 32.7 to 62.0. The field thus spreads out although the width $r_t$ in Eq.~(\ref{eq:radius}) stays fixed.

\begin{table}[!htb]
\centering
\caption{Field in the graphene midplane at $y=0$ and $\lambda=640$~nm. We give the position $x_p$ of the maximum of $F$ on the positive $x$ axis and the centroid $\bar x$ of $I=|E_z/E_0|^2$ over the first 5~nm. The arguments of $I$ are in nm. $\eta_1$ is the current ratio in the first zone. A and B refer to the two grids with vertical conduction. C denotes the controls on grid A.}
\label{tab:data}
{\setlength{\tabcolsep}{3.7pt}
\begin{tabular}{@{}crrrrrr@{}}\toprule
Case & $E_F$ (eV) & $x_p$ (nm) & $F_{\max}$ & $\bar x$ (nm) & $I(2)/I(1)$ & $\eta_1$\\ \midrule
A&0.10&1.0&173.00&1.591&0.622&0.056\\
A&0.50&1.0&123.59&1.917&0.965&0.535\\
A&1.00&2.0&99.81&2.738&6.948&2.967\\
B&1.00&2.0&93.53&2.764&7.018&2.967\\ \midrule
C&0.10&1.0&172.83&1.602&0.657&0\\
C&1.00&1.0&182.87&1.573&0.633&0\\ \bottomrule
\end{tabular}}
\end{table}

In Fig.~\ref{fig:profiles}(a) the dotted and solid curves are both calculated at $E_F=1.00$~eV. On allowing for tunneling, the maximum of $F$ drops from 182.9 to 99.8 and moves from $|x|=1$ to 2~nm (Table~\ref{tab:data}). At $x=4$~nm the amplitude nearly doubles, from 32.3 to 62.0.

The field also increases in the air just above graphene. At $x=4$~nm the sphere surface is at $z\simeq0.61$~nm, leaving 0.27~nm of air between graphene and gold [Fig.~\ref{fig:profiles}(b)]. At $z=0.40$~nm, raising $E_F$ from 0.10 to 1.00~eV increases $F$ from 83.3 to 152.2. In the control it decreases from 84.8 to 77.2. Hence even the direction of the change in the excitation field depends on where one probes the junction. For a Raman measurement~\cite{ref13,gencaslan} one would also need the field at the Stokes frequency at the position of the molecule.

\subsection{Position of the maximum and the intensity centroid}

One might expect the field to move outwards when the conduction current first exceeds the displacement current near the axis. At 640~nm, $\omega\varepsilon_0\varepsilon_b=6.51\times10^4$~S/m. The innermost zone reaches this conductivity first, at $E_F=0.677$~eV. At 0.50~eV the largest value of $\eta$ is only 0.535. Yet the distribution in Fig.~\ref{fig:fields}(e) has already changed appreciably.

To see why, consider the lobe at $x>0$ and write $r=x$. Let the initial intensity $I_{\rm i}(r)=|E_z/E_0|^2$ have a smooth maximum at $r_0$. After a small change $\delta I$ in the profile we have $I'(r_0+\delta r)=0$. To first order,
\begin{equation}\label{eq:shift}
\delta r \simeq -\frac{\delta I'(r_0)}{I_{\rm i}''(r_0)}.
\end{equation}
Since $I_{\rm i}''(r_0)<0$, a larger reduction of intensity on the inner side, with $\delta I'(r_0)>0$, shifts the maximum outwards. Even a reduction on both sides can do this. It is the slope $\delta I^\prime(r_0)$ that enters Eq.~(\ref{eq:shift}). A displacement can thus occur for $\eta<1$.

\begin{figure*}[t]
\centering
\includegraphics[width=.96\linewidth]{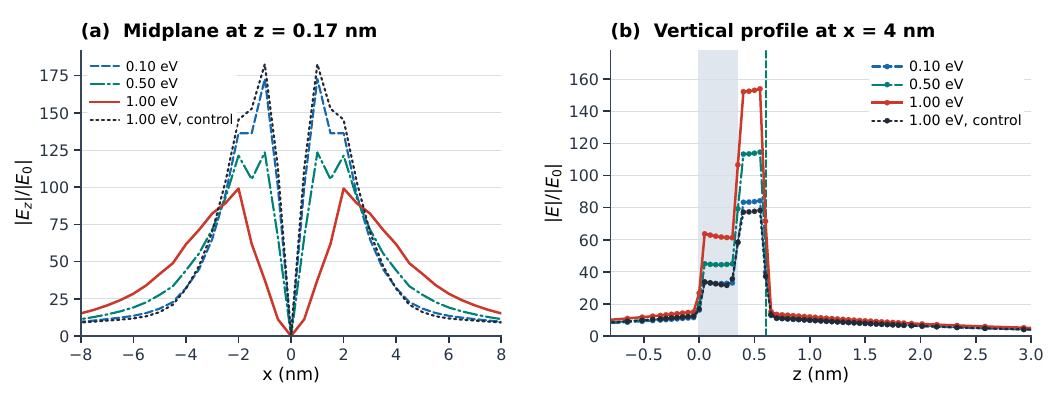}
\caption{Sections through the field profiles at 640~nm for $y=0$. (a) Normal field amplitude at $z=0.17$~nm. (b) Total field amplitude along $z$ at $x=4$~nm. The shaded strip denotes graphene and the vertical dashed line marks the surface of the sphere. Symbols indicate the sampled heights. The black dotted curves give the 1.00~eV control.}
\label{fig:profiles}
\end{figure*}

There is a difficulty in applying Eq.~(\ref{eq:shift}) to the two nearly equal peaks in Fig.~\ref{fig:profiles}(a). At 0.50~eV we find $F=123.59$ at 1~nm and 121.42 at 2~nm. A difference of only 1.8\% determines which sample we call the maximum. On the two planes nearest the interfaces, $z=0.05$ and 0.30~nm, the larger value occurs at 2~nm. On the four intermediate planes and in the midplane it occurs at 1~nm. We give the sampled positions in Table~\ref{tab:data} without fitting a continuous peak.

We can follow the redistribution over the whole lobe by taking the first moment of $I$. For two profiles $I_1$ and $I_2$ on $0\leq x\leq L$ we have
\[
\bar x=\frac{\int_0^L xI\,dx}{\int_0^L I\,dx},\qquad
\bar x_2-\bar x_1=
\frac{\int_0^L(x-\bar x_1)(I_2-I_1)\,dx}
     {\int_0^L I_2\,dx}.
\]
Take $L=5$~nm and $E_F=0.10$ and 0.50~eV. The initial centroid is at 1.591~nm. In the numerator, both $x-\bar x_1$ and the intensity change are negative where the inner part of the lobe weakens. These points therefore contribute to an outward displacement. Summing by the trapezoidal rule, we obtain $+0.235$~nm from the samples inside the initial centroid and $+0.091$~nm from those outside. Most of the 0.326~nm displacement thus comes from the loss of intensity closer to the axis.

By 1.00~eV the centroid has moved outwards by 1.147~nm relative to its position at 0.10~eV. Over the same interval it moves inwards by 0.030~nm in the control. For the parameters used here the centroid has already moved at 0.50~eV, while the displacement current is larger in every zone. With the three values of $E_F$ available we cannot say whether the maximum moves before or after $\eta_1$ reaches unity.

The crossover itself depends on the assumed barrier. Solving $\eta_1=1$ with $\Phi_0=1.25$ and 1.75~eV gives $E_F=0.540$ and 0.822~eV, respectively. With $\Phi_0=1.50$~eV, an increase of the prefactor by a factor of 1.87 would bring the crossover down to 0.50~eV.

\begin{figure*}[t]
\centering
\includegraphics[width=.96\linewidth]{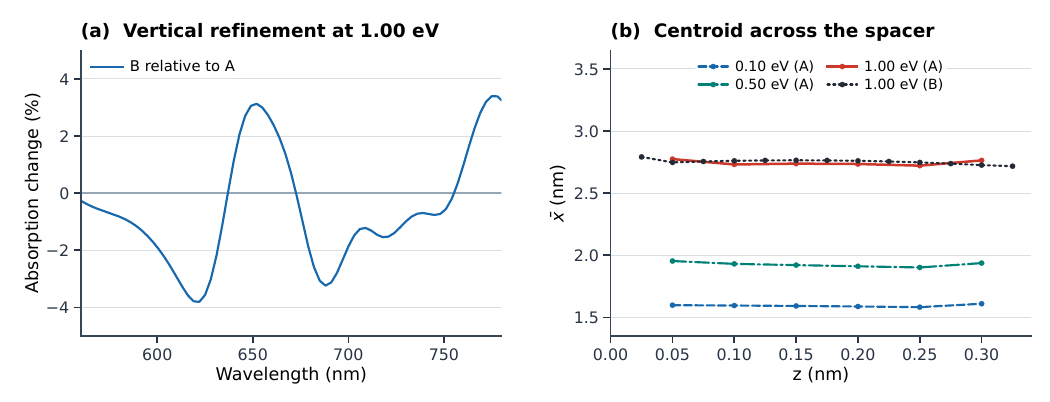}
\caption{(a) Change in absorption, $100(\sigma_{\rm abs,B}/\sigma_{\rm abs,A}-1)$, on reducing the vertical mesh spacing from 0.050 to 0.025~nm at $E_F=1.00$~eV. (b) Centroid of $|E_z/E_0|^2$ along the positive $x$ axis for $y=0$ at 640~nm. Each point corresponds to a grid plane inside graphene. The tunneling conductivity is included in both panels.}
\label{fig:grid}
\end{figure*}

\subsection{Power absorbed in graphene and gold}

At 640~nm we obtain a smaller peak field and a smaller $\mathrm{Im}\,\varepsilon_\parallel$ upon increasing $E_F$. Where, then, is the additional power absorbed?

We first estimate the two contributions from graphene by taking the fields at $z=d/2$ throughout the layer. Dividing the time-averaged Joule loss by $I_0=|E_0|^2/(2Z_0)$, with $Z_0=1/(c\varepsilon_0)$, gives
\begin{equation}\label{eq:loss}
\begin{aligned}
\sigma_{\rm abs}^{(z)}&\simeq Z_0d\int_{r<5\,\mathrm{nm}}\!
\sigma_{\rm tun}\frac{|E_z|^2}{|E_0|^2}\,dA,\\
\sigma_{\rm abs}^{(\parallel)}&\simeq Z_0\,{\rm Re}\,\sigma_{\rm 2D}
\int_A\frac{|\mathbf E|^2-|E_z|^2}{|E_0|^2}\,dA .
\end{aligned}
\end{equation}
Here $A$ is the $76\times76~\mathrm{nm}^2$ area of graphene inside the flux box. The factor $d$ occurs only in the first integral since $\sigma_{\rm 2D}$ is a sheet conductivity. We interpolate the intensities bilinearly and evaluate the first integral separately in each of the five zones.

In the first integral in Eq.~(\ref{eq:loss}), $\sigma_{\rm tun}$ is largest close to the axis, just where $|E_z|^2$ decreases most upon doping. Consequently, when the conductivity increases by a factor of 52.5, the vertical loss increases by a factor of only 10.9 (Table~\ref{tab:power}).

\begin{table}[!htb]
\centering
\caption{Contributions to the absorption cross section at 640~nm in $\mathrm{nm}^2$. The columns $\parallel$ and $z$ refer to currents in the spacer and Au includes both the particle and the mirror. Vol. gives their sum from Eq.~(\ref{eq:vol}) and Flux gives $\sigma_{\rm abs}$ from the inward flux. The last column is $100|\sigma_{\rm vol}/\sigma_{\rm abs}-1|$. The cases are those of Table~\ref{tab:data}.}
\label{tab:power}
{\setlength{\tabcolsep}{3.1pt}\footnotesize
\begin{tabular}{@{}crrrrrrr@{}}\toprule
Case & $E_F$ (eV) & $\parallel$ & $z$ & Au & Vol. & Flux & \%\\ \midrule
A&0.10&179.08&45.01&2167.18&2391.27&2414.86&0.98\\
A&0.50&173.69&256.37&2200.04&2630.10&2659.67&1.11\\
A&1.00&46.59&490.08&2429.28&2965.95&2995.35&0.98\\
B&1.00&50.27&469.52&2483.44&3003.22&3029.28&0.86\\ \midrule
C&0.10&181.43&0.00&2169.49&2350.91&2373.67&0.96\\
C&1.00&40.71&0.00&2223.22&2263.93&2277.58&0.60\\ \bottomrule
\end{tabular}}
\end{table}

For the full calculation we use the complex fields and the diagonal elements of the fitted relative permittivity at each mesh point. Integrating over the volume enclosed by $T_{\rm total}$ gives
\begin{equation}\label{eq:vol}
\sigma_{\rm vol}=\frac{\omega\varepsilon_0}{2I_0}
\sum_j\sum_{\alpha=x,y,z}\mathrm{Im}(\varepsilon_{\alpha j})
|E_{\alpha j}|^2\Delta V_j .
\end{equation}
Here $\Delta V_j$ is the part of cell $j$ inside the box. We pair each field component with the corresponding permittivity. At 640~nm only gold has a negative real part of the permittivity. We assign the remaining lossy terms, including those in partially filled graphene--air cells, to the spacer. The sum agrees with the inward flux to within 1.2\% for all six calculations (Table~\ref{tab:power}).

Consider first the two controls. Raising $E_F$ reduces the in-plane contribution by 140.7~$\mathrm{nm}^2$. The increase in the absorption of gold, 53.7~$\mathrm{nm}^2$, compensates only part of this loss. With tunneling included the in-plane contribution again decreases, this time by 132.5~$\mathrm{nm}^2$. The vertical contribution, however, increases by 445.1~$\mathrm{nm}^2$ and the absorption of gold increases by 262.1~$\mathrm{nm}^2$. We thus obtain a net increase of 574.7~$\mathrm{nm}^2$ from the volume integral and 580.5~$\mathrm{nm}^2$ from the flux.

At fixed $E_F=1.00$~eV on grid A, switching on the vertical conductivity adds 490.1~$\mathrm{nm}^2$ of absorption along $z$ in the spacer. Absorption in gold increases by 206.1~$\mathrm{nm}^2$. Since we use the same dielectric function for gold, this increase comes from the redistribution of the field inside the metal.

For the three chemical potentials on grid A, the midplane approximation gives 44.1, 252.1 and 483.2~$\mathrm{nm}^2$ for the vertical contribution. Its deviation from the volume integral is less than 2.9\% on either grid. For the in-plane contribution at 0.10~eV it gives 138.2~$\mathrm{nm}^2$, 22.8\% below the volume result. We therefore use the volume integrals for the loss in each material.

\subsection{Dependence on the spatial resolution}

We repeated the calculation at 1.00~eV with 13 grid planes inside graphene in place of six [Fig.~\ref{fig:grid}(a)]. The absorption changes by $+1.13\%$ at 640~nm, $+2.71\%$ at 646~nm and $-3.24\%$ at 688~nm. The largest absolute change between 560 and 780~nm is 3.80\% at 622~nm. At 640~nm the midplane maximum remains at $|x|=2$~nm. Its amplitude falls by 6.3\% and the centroid moves by 0.026~nm. We made this comparison only at 1.00~eV with tunneling included. This test alone cannot establish convergence of the relative changes in Fig.~\ref{fig:spectra}(b), which also depend on the 0.10~eV reference.

For the lobe at $x>0$ we compare all six heights on grid A. We obtain $\bar x=1.58$--$1.61$~nm at 0.10~eV, $1.90$--$1.95$~nm at 0.50~eV and $2.72$--$2.77$~nm at 1.00~eV [Fig.~\ref{fig:grid}(b)]. The centroid moves outwards on every plane. We find the same ordering in the midplane when we end the integration at 4 or 6~nm.

The choice of the radial zones can be checked independently of the field. Integrating the continuous conductivity in Eq.~(\ref{eq:vertical}) over a disk of radius $a=5$~nm and dividing by its value at the axis gives, with $u=\Delta z_{\rm air}(r)$,
\[
A_{\rm eff}(a)=2\pi\int_0^{\Delta z_{\rm air}(a)}(R-u)e^{-\beta_{\rm vac}u}\,du
=8.134~{\rm nm}^2 .
\]
The five midpoint values give $8.416~\mathrm{nm}^2$, 3.46\% above the continuous result. Using ten zones reduces this excess to 0.82\%. With the 1.00~eV field on grid A held fixed, the same change reduces the first integral in Eq.~(\ref{eq:loss}) from 483 to 463~$\mathrm{nm}^2$. In this last comparison we vary only the integration weights. It gives no estimate of a change in the peak position.

\subsection{Varying the chemical potential}

In our calculations $E_F$ is a parameter of the conductivity. To relate it to an applied voltage one would have to specify how the graphene is contacted and gated. The upper value $E_F=1.00$~eV corresponds to a carrier density of about $7.3\times10^{13}~\mathrm{cm}^{-2}$. Although graphene plasmons can be tuned by gating~\cite{ref20}, here the gold film can screen the applied field and pin the chemical potential. Lawless \textit{et al.}~\cite{ref5} used nitric acid to dope graphene in a nanoparticle-on-mirror geometry. Such a treatment can also change the spacing. For electrical tuning one could separate graphene from gold by a thin layer of hexagonal boron nitride or $\mathrm{Al}_2\mathrm{O}_3$ and use an electrolyte top gate. The insulator would change both the gap width and the barrier in Eq.~(\ref{eq:vertical}).

\section{Conclusion}

An effective tunneling conductivity can reverse the change in absorption upon doping graphene in a nanoparticle-on-mirror cavity. At 640~nm the in-plane loss decreases in both calculations. With tunneling included, the largest increase in loss comes from currents normal to graphene. Even the increase in the absorption of gold alone exceeds the reduction in in-plane loss.

At $E_F=1.00$~eV the cavity absorbs 31.5\% more at 640~nm with tunneling included, although the peak field in the graphene midplane is nearly halved. The redistribution is apparent already at 0.50~eV. The maximum is still 1~nm from the axis, but the centroid has moved out by 0.33~nm. Most of this displacement comes from the loss of intensity on the inner side of the lobe, where the displacement current is still larger than the conduction current.

\section*{Funding}
This research received no specific external funding.

\section*{Disclosures}
The authors declare no conflicts of interest.

\section*{Data availability}
The data underlying this work are available from the authors upon reasonable request.

\appendix
\section{Numerical parameters}

The full domain spans $-90$ to 90~nm in $x$ and $y$, and $-60$ to 140~nm in $z$. We use antisymmetric and symmetric boundary conditions at $x=0$ and $y=0$, respectively. The lower boundary lies 60~nm inside the gold mirror and is metallic. Stretched-coordinate perfectly matched layers terminate the other three sides. The outer scattering monitor is 35~nm from the lateral absorbing boundaries. We use a maximum simulation time of 200~fs and an automatic shutoff level of $10^{-5}$.

The total-field scattered-field source extends from $-47$ to 47~nm along both lateral directions and from $-30$ to 95~nm along $z$. The inner and outer flux boxes have dimensions $76\times76\times80$ and $110\times110\times150~\mathrm{nm}^3$, with centers at $z=30$ and 35~nm, respectively. We sample 151 wavelengths at intervals of 3~nm. For a nominal source amplitude of 10~V/m we obtain $|E_0|=\sqrt{2I_0/(c\varepsilon_0)}=9.986$~V/m at 640~nm.

For $|x|,|y|\leq10$~nm and $-0.30\leq z\leq1.80$~nm we set $\Delta x=\Delta y=0.50$~nm. We use $\Delta z=0.050$~nm on grid A and 0.025~nm on grid B, with a minimum allowed step of 0.01~nm. We use conformal variant 0, mesh accuracy 5 and a Courant factor of 0.8. We obtain the midplane profiles from the $xy$ monitor at $z=0.17$~nm and the height dependence from the $xz$ monitor at $y=0$.

We fit the diagonal components of the permittivity over 380--870~nm with passive multicoefficient models, allowing up to eight coefficients. At $E_F=1.00$~eV the fit gives $\varepsilon_\parallel=6.494+1.519i$ at 640~nm, compared with $6.469+1.508i$ from Eq.~(\ref{eq:parallel}). At 697~nm the fitted imaginary part is 0.605 and Eq.~(\ref{eq:parallel}) gives 0.549.

At 640~nm the two calculations at 1.00~eV have identical in-plane permittivities on grid A. At 0.10~eV the sampled values differ in some interface cells at $z=0.35$~nm. All partly filled graphene--air cells contribute 5.95~$\mathrm{nm}^2$ with tunneling and 8.24~$\mathrm{nm}^2$ in the control. The differing samples account for 1.95~$\mathrm{nm}^2$ of the latter. Their effect on the field is unknown, so we draw no conclusion from the small difference at 0.10~eV.

\end{document}